\documentclass[aps,prl,reprint,groupedaddress]{revtex4-2}
\usepackage{graphicx}
\begin{document}

% Use the \preprint command to place your local institutional report
% number in the upper righthand corner of the title page in preprint mode.
% Multiple \preprint commands are allowed.
% Use the 'preprintnumbers' class option to override journal defaults
% to display numbers if necessary
%\preprint{}

%Title of paper
\title{A 1.1 km Baseline Quantum-Enhanced Optical Stellar Interferometer with Nanoradian Angular Resolution}

% repeat the \author .. \affiliation  etc. as needed
% \email, \thanks, \homepage, \altaffiliation all apply to the current
% author. Explanatory text should go in the []'s, actual e-mail
% address or url should go in the {}'s for \email and \homepage.
% Please use the appropriate macro foreach each type of information

% \affiliation command applies to all authors since the last
% \affiliation command. The \affiliation command should follow the
% other information
% \affiliation can be followed by \email, \homepage, \thanks as well.
% 在现有 \documentclass 选项中加入 superscriptaddress，例如：
% \documentclass[aps,prl,reprint,superscriptaddress]{revtex4-2}
% 文档类示例：
% \documentclass[aps,prl,reprint,groupedaddress]{revtex4-2}

\author{Cheng Wu$^{1,2,3}$}
\thanks{These authors contributed equally to this work.}
\author{Zhou-Yu Tu$^{1,2,3}$}
\thanks{These authors contributed equally to this work.}
\author{Yu-Yang Songsheng$^{4}$}
\thanks{These authors contributed equally to this work.}
\author{Liang Huang$^{5}$}
\thanks{These authors contributed equally to this work.}
\author{Ji-Gang Ren$^{1,2,3}$}
\thanks{These authors contributed equally to this work.}
\author{Min-Wen Jiang$^{1,2,3}$}
\author{Ye-Wen Yang$^{1,2,3}$}
\author{Meng Yang$^{1,2,3}$}
\author{Zu-Yang Wan$^{1,2,3}$}
\author{Xue-Jiao Li$^{1,2,3}$}
\author{Ziliang Xu$^{5}$}
\author{Hao Qin$^{1,2,3}$}
\author{Ke-Yuan Li$^{1,2,3}$}
\author{Si-Yuan Sun$^{1,2,3}$}
\author{Yi-Xi Zeng$^{1,2,3}$}
\author{Ya-Qian Hu$^{1,2,3}$}
\author{Wang-Da Liu$^{1,2,3}$}
\author{Yanting Lu$^{6}$}
\author{Guang-Wen Yu$^{1,2,3}$}
\author{Hai-Lin Yong$^{1,2,3}$}
\author{Guo-Dong Wei$^{1,2,3}$}
\author{Jiang-Hong Lei$^{1,2,3}$}
\author{Ziqing Jiang$^{3}$}
\author{Hui-Nan Wu$^{1,2,3}$}
\author{Bo Li$^{1,2,3}$}
\author{Yu-Huai Li$^{1,2,3}$}
\author{Weiyue Liu$^{3}$}
\author{Hongxin Xu$^{7}$}
\author{Hao Li$^{7}$}
\author{Ye-Fei Yuan$^{8}$}
\author{Lixing You$^{7}$}
\author{Dong Xu$^{9,10}$}
\author{Fei Zhou$^{3,11}$}
\author{Chen Yao$^{10}$}
\author{Ge-Sheng Pan$^{1,2,3}$}
\author{Zhongwen Hu$^{6}$}
\author{Hai-Feng Jiang$^{1,2,3}$}
\author{Sheng-Kai Liao$^{1,2,3}$}
\author{Juan Yin$^{1,2,3}$}
\author{Feihu Xu$^{1,2,3}$}
\author{Qiang Zhang$^{1,2,3,11}$}
\author{Jian-Min Wang$^{4,9}$}
\author{Yuan Cao$^{1,2,3}$}
% \email{yuancao@ustc.edu.cn}
\author{Cheng-Zhi Peng$^{1,2,3,12}$}
% \email{pcz@ustc.edu.cn}
\author{Jian-Wei Pan$^{1,2,3}$}
% \email{pan@ustc.edu.cn}

\affiliation{$^{1}$Hefei National Research Center for Physical Sciences at the Microscale and School of Physical Sciences, University of Science and Technology of China, Hefei 230026, China}

\affiliation{$^{2}$Shanghai Research Center for Quantum Sciences and CAS Center for Excellence in Quantum Information and Quantum Physics, University of Science and Technology of China, Shanghai 201315, China}

\affiliation{$^{3}$Hefei National Laboratory, University of Science and Technology of China, Hefei 230088, China}

\affiliation{$^{4}$State Key Laboratory of Particle Astrophysics, Institute of High Energy Physics, Chinese Academy of Sciences, Beijing 100049, China}

\affiliation{$^{5}$China Telecom Quantum Information Technology Group Corporation Limited, Hefei 230088, China}

\affiliation{$^{6}$Nanjing Institute of Astronomical Optics \& Technology, Chinese Academy of Sciences, Nanjing 210042, China}

\affiliation{$^{7}$State Key Laboratory of Functional Materials for Informatics, Shanghai Institute of Microsystem and Information Technology, Chinese Academy of Sciences, Shanghai 200050, China}

\affiliation{$^{8}$School of Astronomy and Space Science, University of Science and Technology of China, Hefei 230026, China}

\affiliation{$^{9}$National Astronomical Observatories, Chinese Academy of Sciences, Beijing 100101, China}

\affiliation{$^{10}$Altay Astronomical Observatory, Altay 836500, China}

\affiliation{$^{11}$Jinan Institute of Quantum Technology and CAS Center for Excellence in Quantum Information and Quantum Physics, University of Science and Technology of China, Jinan 250101, China}

\affiliation{$^{12}$New Cornerstone Science Laboratory, School of Emergent Technology, University of Science and Technology of China, Hefei 230026, China}

%\email[]{Your e-mail address}
%\homepage[]{Your web page}
%\thanks{}
%\altaffiliation{}
% \affiliation{}

%Collaboration name if desired (requires use of superscriptaddress
%option in \documentclass). \noaffiliation is required (may also be
%used with the \author command).
%\collaboration can be followed by \email, \homepage, \thanks as well.
%\collaboration{}
%\noaffiliation

% \date{\today}

\begin{abstract}

% Improving the angular resolution of telescopes is a central goal of observational astronomy. Stellar interferometry coherently combines light from separated telescopes to surpass the diffraction limit of individual apertures. 
% However, stringent phase-control and beam-transport
% requirements have limited optical interferometers to hundred-meter baselines.
% Here, leveraging technologies from quantum communication and precision metrology, we perform the first on-sky field experiment of a 1.1-km-baseline optical stellar interferometer.
% We replace free-space beam transport with easily deployable optical fiber links and apply phase-control techniques developed for long-distance fiber-based quantum communication to connect distant telescopes coherently. 
% Meanwhile, we further develop a new method for amplitude interferometry that extracts fringe visibility from second-order photon-count correlations between the anticorrelated interference outputs, achieving standard-quantum-limit precision even under strong phase noise and low photon flux. 
% To show its ability to enhance astronomical interferometry, we directly measure the angular diameter of 102 Herculis, achieving nanoradian-level angular resolution—about an order of magnitude better than that of existing optical stellar interferometers.
% Our approach could readily scale to optical baselines of tens of kilometers, demonstrating how the integration of quantum communication, precision metrology, and optical astronomy can push the boundaries of astronomical observation.

Improving the angular resolution of telescopes is a central goal of observational astronomy. 
Astronomical interferometry coherently combines light from separated telescopes, enabling increased angular resolution beyond the single-aperture diffraction limit.
However, stringent phase-control and beam-transport requirements have limited optical interferometers to hundred-meter baselines. 
Here, leveraging technologies from long-distance fiber-based quantum communication and precision metrology, we perform the first on-sky field experiment of a 1.1-km-baseline fiber-linked optical stellar interferometer and directly measure the angular diameter of 102 Herculis, achieving nanoradian-level angular resolution—about an order of magnitude better than that of existing optical stellar interferometers.
Our method could readily scale to tens-of-kilometer optical baselines, opening a route toward quantum-enhanced stellar interferometry. 

\end{abstract}

\maketitle
Improving telescope angular resolution is a persistent pursuit in astronomy, driven by the desire to resolve ever-finer structures in the Universe~\cite{Monnier2003,Eisenhauer2023}.
Angular resolution depends on the ratio of the observing wavelength to the aperture diameter: the larger the aperture and the shorter the wavelength, the finer the angular resolution. 
Astronomical interferometry ingeniously addresses this goal by coherently combining signals from multiple spatially separated telescopes, extending the effective aperture to the longest baseline between them and thereby overcoming the angular-resolution limits imposed by individual telescope apertures. 
This technique has been implemented at both radio and optical wavelengths.

\begin{figure*}
	\centering
	\includegraphics[width=0.7\textwidth]{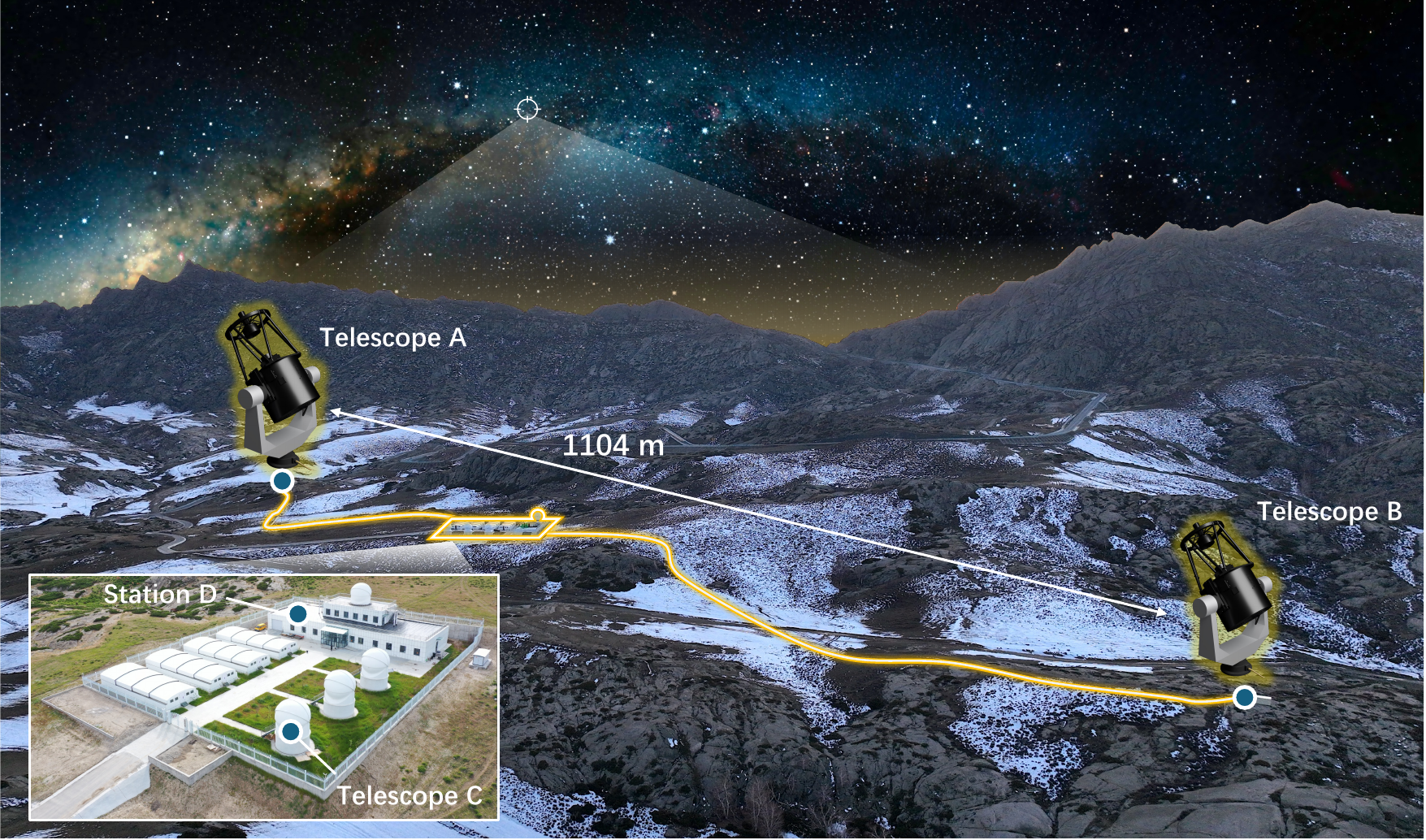}
     \caption{\textbf{Aerial view of the three-telescope interferometer at the Altay Observatory.}
     Telescopes~A, B, and C are each connected via a $1~\rm{km}$ optical fiber to the laboratory at Station~D, which houses the fiber-based interferometric system. The baseline lengths between Telescopes \(B_{A-B}\), \(B_{A-C}\), and \(B_{B-C}\) are $1104~\rm{m}$, $607~\rm{m}$, and $519~\rm{m}$, respectively. Telescopes~A and B each have an aperture diameter of $0.6~\rm{m}$, while Telescope~C has an aperture diameter of $1~\rm{m}$.}
	 \label{fig:setup1}
\end{figure*}

At radio wavelengths, long-baseline interferometry has enabled high-resolution astronomical observations, most notably through the Event Horizon Telescope (EHT), which captured the first horizon-scale image of the supermassive black hole~\cite{EHT2019}. 
Nonetheless, further gains in angular resolution for radio interferometers are fundamentally limited, since EHT already exploits baselines comparable to Earth's diameter. 
Optical interferometry leverages the much shorter optical wavelengths to achieve substantially finer angular resolution, attaining EHT-comparable resolution with baselines on kilometre-scale.
Hectometer-scale optical interferometers, represented by the Center for High Angular Resolution Astronomy (CHARA) Array and the Very Large Telescope Interferometer (VLTI), have achieved milliarcsecond angular resolution~\cite{Monnier2003,tenBrummelaar2005,Gravity2017}, enabling direct imaging of stellar surfaces and precision tests of general relativity near the Galactic Center black hole~\cite{Monnier2007,Roettenbacher2016,Gravity2020}. 
At optical wavelengths, however, interferometry demands stringent control of the differential optical path. 
Existing optical interferometers therefore require dedicated beam-transport pipes and delay-line infrastructure, making expansion beyond the current hundred-meter baselines~\cite{Monnier2003,tenBrummelaar2005,Gravity2017} highly challenging.

Recent advances in quantum networks have provided a quantum-enhanced route to break the baseline limit of optical interferometry.
Quantum teleportation enables quantum-state transfer and nonlocal measurements using pre-shared entanglement and classical communication, while quantum repeaters extend these capabilities over long distances~\cite{Bouwmeester1997,Pan1998,Pan2001,Pan2003,Yuan2008,Pan2012,Yin2017,Ren2017,Liao2017,chen_integrated_2021,Liu2024,knaut2024,lu2026,liu2026}.
Inspired by these capabilities, quantum-network-assisted telescope architectures have been proposed to circumvent the need for direct starlight transport between telescopes~\cite{Gottesman2012,Khabiboulline2019}, and recent experiments have been reported~\cite{Brown2023,Stas2026,wang2026}.
Although these experiments used kilometer-scale indoor fiber links to connect spatially separated quantum memories in the laboratory, the bandwidths of quantum memories ($\sim 10 \mathrm{MHz} - 1 \mathrm{GHz}$) is far smaller than that of real starlight ($\sim 10 \mathrm{THz}$), resulting in a starlight reception rate of only $10^{-4} - 10^{-6}$, limiting its direct application to astronomical interferometry.

\begin{figure*}
	\centering
	\includegraphics[width=0.7\textwidth]{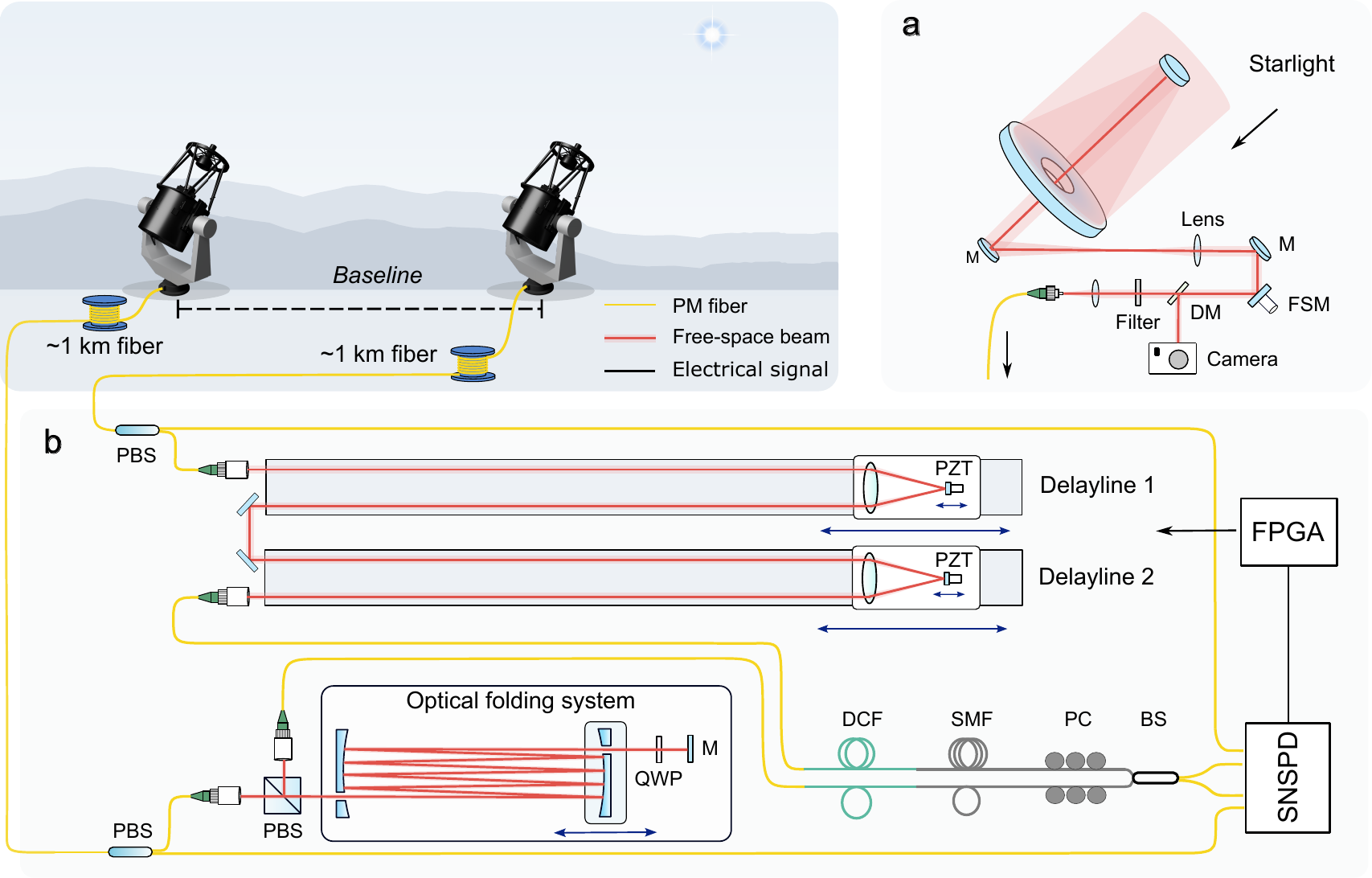}
\caption{\textbf{Experimental setup for stellar interferometry: telescope optics and fiber interferometric system.}
\textbf{a}, Experimental setup of the telescope optical system. Starlight collected by the primary and secondary mirrors is collimated into a parallel beam by a 76 mm focal-length eyepiece, and then split by a dichroic mirror (DM). The main camera detects the visible band, while the infrared light, with a central wavelength of \(1565~\mathrm{nm}\) and a bandwidth of \(40~\mathrm{nm}\), is coupled into a polarization-maintaining single-mode fiber through a 60 mm collimator. A two-stage tracking scheme is implemented: a guide-star camera provides coarse alignment and feedback to the telescope mount, while the main camera determines the stellar position and controls a fast steering mirror (FSM) for high-precision pointing correction. 
\textbf{b}, Experimental setup of the fiber interferometric system, consisting of an optical delay-line system, a fiber dispersion-compensation system, and a detection system. Photons collected by different telescopes are transmitted to the interferometric system through 1 km optical fibers. In each arm, a PBS separates the photons into a monitoring channel and a science channel. Photons in the monitoring channel are detected for photon-flux monitoring, while photons in the science channel pass through the delay-line system, the light-folding system, and the dispersion-compensation system (DCF). They then interfere at a fiber beam splitter (BS). The interference signals are converted into electrical signals by the detectors, and their arrival times are recorded by a FPGA. The interferometric data are finally obtained through post-processing.}
\label{fig:fiber}
\end{figure*}

In this work, using phase-control and the photon correlation techniques developed for long-distance fibre-based quantum communication, we demonstrate a new route to quantum-enhanced stellar interferometry, turning a theoretical concept into reality. 
First, we replace free-space beam transport with easily deployable optical fiber quantum channels and apply phase-control and dispersion-compensation techniques developed for quantum communication to connect distant telescopes coherently. 
Second, we develop a new method for amplitude interferometry that enhances measurement sensitivity under strong phase noise and low photon flux, achieving near-standard-quantum-limit precision. 
Building on these advances, we realize the fiber-linked three-telescope array for long-baseline optical stellar interferometry. We detect stellar interference on baselines up to $1.1~{\rm km}$ and observe the blue subgiant 102~Her with an H-band magnitude of $m_H=4.82~{\rm mag}$, measuring an angular radius of $\alpha=0.127\pm0.004~{\rm mas}$. The visibility precision approaches the photon shot-noise limit even under low-photon-flux conditions. 
The angular-diameter measurement precision achieved in this work is nearly an order of magnitude better than that reported in published VLTI measurements~\cite{Lacour2019}. 
By combining deployable fiber quantum channels with photon-correlation measurements, our work thus establishes a powerful new route for advancing optical stellar interferometry, laying the foundation for quantum-enhanced astronomy.

%\section*{Experiment of Stellar Interferometry over 1.1 km Baseline}
Over the past two decades, long-distance quantum communication has driven major advances in efficient and stable telescope-based photon collection, coherence-preserving quantum-state transmission, and single-photon detection with near-unity system efficiency~\cite{yin2012quantum,Yin2017,Liao2017,liu_device-independent_2018,Reddy2020,Liu2023,Li2025Jinan,Zhuang2025}. Collectively, these developments have made fiber-linked long-baseline optical stellar interferometry technically accessible.
The experiment was conducted at the Altay Observatory in Xinjiang, China, as shown in Fig.~\ref{fig:setup1}. The interferometer comprises three telescopes (A, B, and C), with aperture diameters of \(0.6~\mathrm{m}\) for telescopes A and B and $1.0~\mathrm{m}$ for telescope C, providing baseline lengths of \(B_{\rm AB}=1104~\mathrm{m}\), \(B_{\rm AC}=607~\mathrm{m}\), and \(B_{\rm BC}=519~\mathrm{m}\). Stellar photons collected by each telescope are transmitted through an approximately \(1~\mathrm{km}\)-long polarization-maintaining single-mode fiber link to the interferometric system housed in Station~D, where they undergo optical-delay adjustment and chromatic-dispersion compensation before being coherently combined.

The experimental setup is shown in Fig.~\ref{fig:fiber}. The telescope optical systems build on photon-collection techniques developed for free-space quantum communication~\cite{yin2012quantum,Yin2017,Liao2017,Li2025Jinan}. Active stellar tracking maintains the coupling of starlight into the single-mode fibers, with an observing band centered at \(1565~\mathrm{nm}\) and a bandwidth of \(40~\mathrm{nm}\). Details of the telescope locations, optical configurations, and tracking systems are provided in Methods.

Replacing free-space beam-transport pipes with optical fibers enables flexible connections between telescopes across complex terrain, but can introduce optical-path fluctuations, polarization mismatch and differential chromatic dispersion~\cite{Huss2000,Allured2021}. Drawing on techniques developed for long-distance fiber-based quantum communication~\cite{chen2021,Liu2023,Zhuang2025}, we combine static polarization and dispersion compensation with closed-loop optical-path control to maintain high coherence during starlight transmission.

For static compensation, we use polarization-maintaining fibers and polarization control to preserve polarization matching between the interferometric arms. Zero-dispersion fiber modules compensate differential chromatic dispersion and provide selectable fixed optical-path delays from approximately $30$ to $590~{\rm m}$ in increments of about $80~{\rm m}$. After dispersion calibration of all three fiber links, the measured system visibility remains above $0.9$.

Earth’s rotation continuously changes the geometric optical-path difference between the telescopes. For each observation, we calculate the required geometric delay from the target coordinates and projected baseline, then track it using closed-loop control. Coarse compensation combines the selected fixed delays from the zero-dispersion fiber modules with a folded optical path and a metre-scale free-space delay line, providing hundreds of metres of optical-path coverage with positioning accuracy at the $100~{\rm nm}$ level. A high-speed piezoelectric transducer (PZT) nanopositioner corrects residual optical-path differences and tracks the wavepacket at finer resolution. This delay architecture draws on compact schemes developed for single-photon interferometry~\cite{Wu2024} and addresses the large geometric delays required at kilometre-scale baselines, which pose substantial site and engineering challenges for conventional free-space systems such as CHARA and VLTI~\cite{tenBrummelaar2005,Gravity2017}.

After beam combination, photons are detected by superconducting nanowire single-photon detectors (SNSPDs), and an FPGA time-tags their arrival in each detection channel. Inter-channel photon coincidences are used to estimate the squared fringe visibility, $V^2$; the measurement principle is described in detail below. By scanning the metre-scale delay line across the wavepacket, we identify the interference envelope and determine its offset from the predicted delay. The photon-coincidence results are calculated in real time and fed back to the delay line for coarse correction, while the PZT nanopositioner compensates the residual optical-path difference and tracks the wavepacket. This closed-loop scheme enables micrometre-scale wavepacket-tracking precision and stable visibility measurements under very low photon-count conditions.

\begin{figure}
	\centering
	\includegraphics[width=1\linewidth]{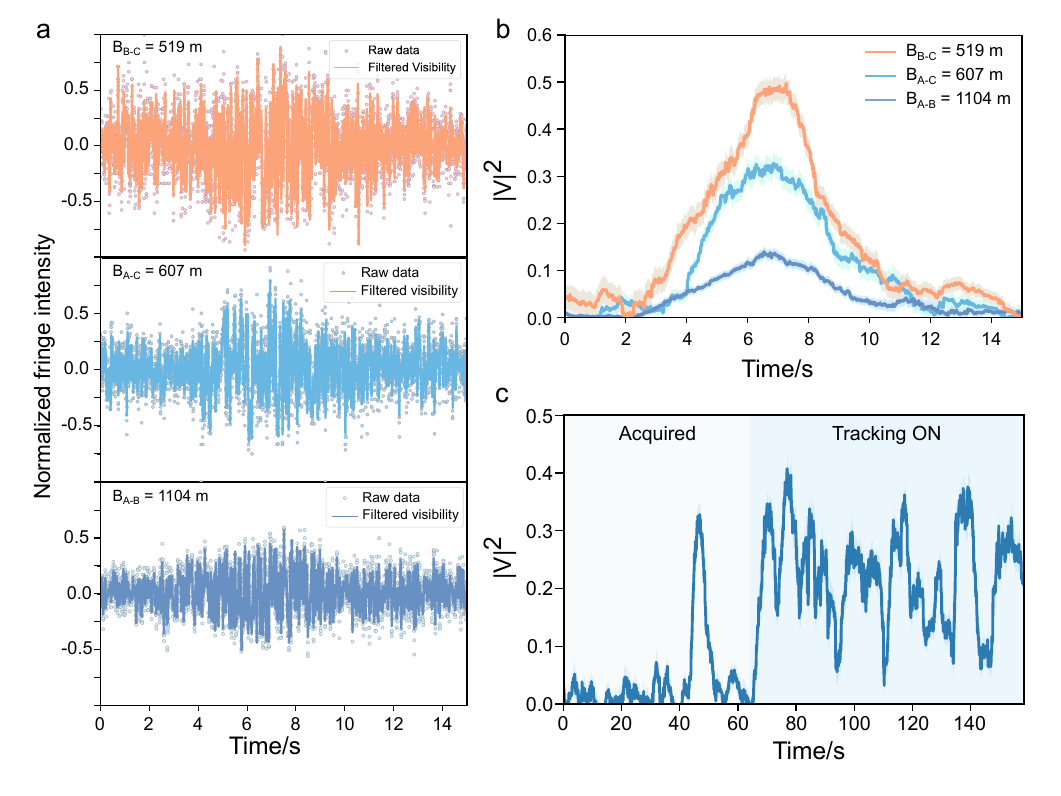}
\caption{\textbf{Stellar interference measurements of 102~Her at multiple baselines.}
\textbf{a}, Time-domain stellar interference fringes measured at baseline lengths of $519~{\rm m}$, $607~{\rm m}$, and $1104~{\rm m}$. Photon counts are sampled using a $4~{\rm ms}$ time window to calculate the temporal visibility, and the displayed curves are obtained after filtering.
\textbf{b}, Temporal squared visibility, $|V|^2$, extracted through coincidence counting from the data in \textbf{a} for the $519~{\rm m}$, $607~{\rm m}$, and $1104~{\rm m}$ baselines.
\textbf{c}, Wave-packet center localization. The visibility signal is acquired by repeatedly scanning the optical path difference. For each scan, only the position corresponding to the maximum visibility is identified as the wave-packet center and retained for the subsequent estimation of the stellar angular radius.}
\label{fig:Results1}
\end{figure}

%\section*{Amplitude interferometry using photon-count correlations}
In astronomical observations, detecting fainter sources generally enables access to a more distant and earlier Universe. Although optical interferometry provides exceptionally high angular resolution, precision differential phase measurements and fringe tracking require sufficient photon flux, often restricting observations to relatively bright targets. Improving the limiting magnitude is therefore essential for extending high-angular-resolution interferometry to studies of the deep Universe.

Atmospheric turbulence and instrumental vibrations induce time-varying phase differences between the interferometer arms. For integration times longer than the characteristic coherence time, often set by atmospheric turbulence, phase fluctuations wash out first-order fringes and reduce visibility~\cite{Roddier1981,Kellerer2007,Tatulli2007,Lacour2019}. Shorter integration windows mitigate phase averaging but yield few detected photons per window, increasing shot-noise uncertainty at low flux~\cite{Tatulli2007}. This trade-off between phase-noise-induced coherence loss and photon shot noise limits high-precision visibility measurements of faint targets. Here, we estimate the amplitude-interferometric fringe visibility from photon-count correlations between the anticorrelated output channels after beam combination.

Advances in high-efficiency single-photon detection provide a means of addressing this challenge~\cite{liu_device-independent_2018,Reddy2020}. 
Motivated by the phase-insensitive character of second-order correlation measurements, we consider time-resolved photon-count correlations between the two complementary outputs of the beam combiner. Within a time window $\tau_{\rm c}$ shorter than the atmospheric coherence time, the phase can be approximated as a constant, $\delta\phi_i$, such that photons detected within the same window carry nearly identical optical-path and phase information. Over the full acquisition, the phase---arising primarily from atmospheric turbulence, fiber fluctuations, delay-line residuals, and instrumental vibrations---samples the interval $[0,2\pi)$ uniformly. Phase samples from windows separated by more than the coherence time can be treated as approximately independent.

For a balanced beam combiner, the probabilities of detecting a photon at the two complementary output channels during the $i$th time window follow the Michelson interference relation and are given by
\begin{equation}
    P_{1,2}^{(i)}= \frac{1}{2}\left[1\pm V\cos\delta\phi_i \right],
\end{equation}
where $V$ is the interferometric visibility amplitude. In the absence of interference, $V=0$ and the two outputs have equal detection probabilities. When interference is present, the $\pi$ phase difference between the complementary outputs produces anticorrelated photon-count fluctuations: photon pairs detected within the same coherence window are more likely to emerge from the same output port than from different ports.
The visibility can therefore be extracted from coincidence statistics between the two outputs. Defining $\hat{n}_j$ as the photon-number operator for the output channel $j$, the normalized second-order correlation is
\begin{equation}
    \left\langle c^{(2)} \right\rangle_{\phi}=
    \frac{\left\langle \hat{n}_1\hat{n}_2 \right\rangle_{\phi}}{\left\langle \hat{n}_1 \right\rangle_{\phi}\left\langle \hat{n}_2 \right\rangle_{\phi}}
        =1-\left\langle V^2\cdot\cos^2\delta\phi \right\rangle_{\phi}
    =1-\frac{1}{2}|V|^2,
\end{equation}
where $\langle\cdot\rangle_{\phi}$ denotes an ensemble average over the random phase, equivalent to a time average in the experiment. For a uniform phase distribution, $\langle\cos^2\delta\phi\rangle_{\phi}=1/2$; consequently, the dependence on the instantaneous random phase is removed, while the squared visibility is retained (see the Method for more details).
When \(M\) statistically independent time windows are accumulated, the variance of the squared-visibility scales as \(M^{-1}\), thereby reducing the impact of photon shot noise on the measurement precision through statistical averaging.

Importantly, the mean photon number within an individual time window may be only a few photons or even less than one. The method remains applicable because the visibility estimator is accumulated over many time windows, provided that the system is maintained near the center of the interference wave packet, the background photon flux and detector dark-count rates remain sufficiently low, and adequate total integration time is available. 
Our method does not require continuous fringe-phase tracking and robustly recovers the interferometric visibility of faint targets even in the presence of strong phase noise. When a phase-reference star is available, it further relaxes the brightness requirement, permitting the use of fainter reference stars.

\begin{figure}
    \centering
    \includegraphics[width=1\linewidth]{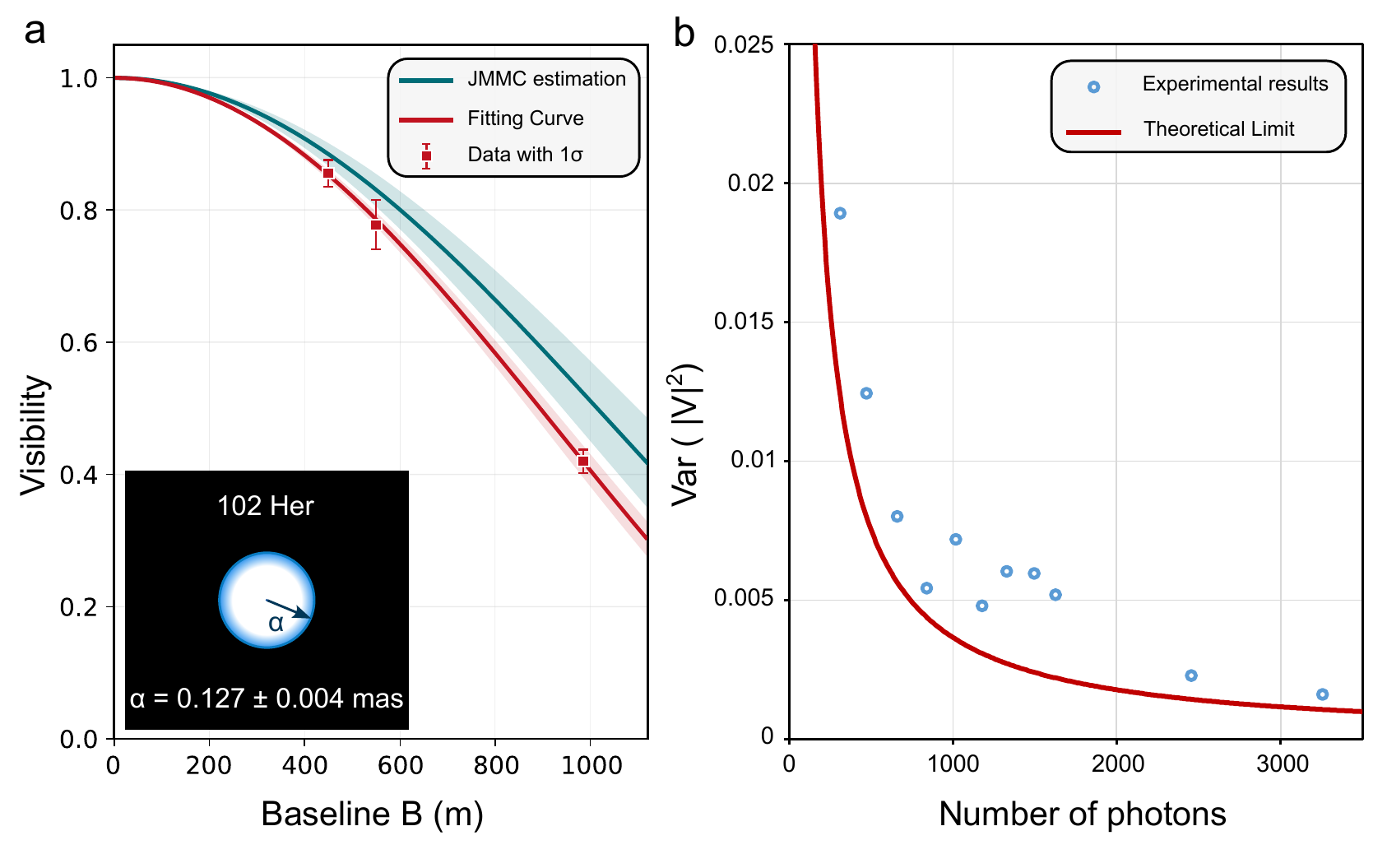}
  \caption{\textbf{Angular-radius fit and measurement uncertainty as a function of photon number.}
\textbf{a}, The angular radius of 102~Her is determined to be $\alpha=0.127\pm0.004~{\rm mas}$ by fitting the interferometric visibilities measured at different projected baselines. The red data points and error bars represent the mean and standard deviation, respectively, obtained from repeated visibility measurements after calibration; the red curve represents the best-fit result, and the blue curve shows the visibility predicted using the JMMC H-band uniform-disk angular radius of $\alpha_{\rm JMMC}=0.112\pm0.009~{\rm mas}$~\cite{bourges2017vizier}. \textbf{b}, Variance of the measured squared visibility, $|V|^2$, as a function of photon number. The blue points show the experimental results obtained at different accumulated photon numbers, and the red line indicates the theoretical variance limit imposed by photon shot noise.}
    \label{fig:results2}
\end{figure}

%\section*{The Results of Stellar Interference}

On September 15, 2025, we first detected stellar interference from 12~Vul using the \mbox{A--B} telescope pair, corresponding to a baseline of $1104~{\rm m}$. Subsequent interferometric observations were carried out using the \mbox{A--C} and \mbox{B--C} telescope pairs, with baseline lengths of $607~{\rm m}$ and $519~{\rm m}$, respectively. Beginning on May 24, 2026, we conducted interferometric observations of 102~Her on all three baselines. To account for uncertainties in the measured and calculated optical path differences, the delay line was operated with an offset velocity of $0.015~{\rm mm\,s^{-1}}$ relative to the theoretically predicted trajectory, thereby scanning the optical path difference around its expected value. Stellar interference was observed when the residual total optical path difference was reduced to within the coherence length of the detected starlight.

We performed multi-baseline observations of 102~Her and successfully detected stellar interference on each baseline, as shown in Fig.~\ref{fig:Results1}a. 
At an average detected stellar photon count rate of only $\sim1.7~{\rm kcps}$, the photon-coincidence method achieves a visibility signal-to-noise ratio of ${\rm SNR}_{V}=|V|/\sigma_{|V|}>10$ without a dedicated fast fringe tracker. 
A photon-number-matched comparison with reported VLTI/GRAVITY performance indicates an approximately order-of-magnitude improvement in visibility measurement precision~\cite{Lacour2019}, highlighting the method's capability for precise interferometry under low-photon-flux conditions.
Because the method requires only tracking of the wave-packet envelope, without relying on a bright phase-reference star or a dedicated high-speed fringe tracker, it can substantially enhance faint-target sensitivity and expand the range of sources accessible to optical interferometric observations.

The interferometric visibility at each projected baseline was extracted from the second-order photon-pair correlations, as shown in Fig.~\ref{fig:Results1}b, and the angular radius of 102~Her was inferred by fitting the measured baseline--visibility relation to the uniform-disk model derived from the van Cittert--Zernike theorem~\cite{vanCittert1934,Zernike1938,Berger2007} (see the Method for more details). 
This is the first direct spatial resolution of 102~Her using optical interferometry and the first interferometric determination of its angular size. The fit yields an angular radius of $\alpha=0.127\pm0.004~{\rm mas}$, approximately $10\%$ larger than the previous indirect estimate based on the stellar effective temperature. 
Future observations of calibrator stars will enable more accurate calibration of the system visibility and assessment of this discrepancy. 
As shown in Fig.~\ref{fig:results2}a, the red data points and error bars represent the corrected visibility measurements, from which the angular radius is obtained. Figure~\ref{fig:results2}b shows that, as the accumulated photon number $N$ increases, the variance of the visibility decreases approximately as $N^{-1}$, consistent with the photon shot-noise limit.

%\section*{Conclusion and Discussion}
Frontier studies of exoplanet surfaces and clouds~\cite{Gravity2019}, extreme gravity near the black holes~\cite{Gravity2026}, compact binaries emitting gravitational waves~\cite{songsheng2019}, and geometric distances of high-redshift quasars \cite{wang2020} require imaging resolutions on the order of tens to hundreds of microarcseconds, and in some cases, astrometric precision below one microarcsecond. These requirements motivate the development of optical and near-infrared interferometric baselines spanning several kilometers~\cite{bourdarot2024kilometer}.
Recently, we also learned that ESO is spearheading the Expanding Horizons Letter of Intent—Kilometer Baseline Interferometer—which aims to actively plan for and establish future kilometer-scale facilities~\cite{eso_next}. Our work is therefore particularly timely, marking a solid step toward accelerating the development of this field.
 
In this work, we combine quantum technology, optical astronomical observation, and precision metrology to achieve the first on-sky demonstration of a kilometre-scale optical stellar interferometer and directly measure the angular diameter of the star 102 Her. 
This architecture offers a practical pathway toward highly sensitive, kilometre-scale quantum-enhanced optical interferometric arrays without relying on a bright phase-reference star or a dedicated high-speed fringe tracker. Further advances in low-loss transmission fibers, including hollow-core fibers~\cite{petrovich_broadband_2025}, and long-distance optical-path control could enable baselines of several tens of kilometres with reduced engineering complexity, providing finer angular resolution and broader scientific capabilities.

This approach is particularly suitable for observatories hosting multiple telescopes within a geographically concentrated region. For example, future optical telescopes with apertures of $2~{\rm m}$ and larger at the Lenghu Observatory~\cite{deng2021} in Qinghai, China, could be interconnected through deployable fiber links and progressively integrated into a kilometer-scale, large-aperture interferometric array. 
The same approach also provides a feasible means for existing facilities such as VLTI to connect neighboring telescopes or large-aperture facilities and extend their baselines to the kilometer scale with substantially lower engineering complexity than beam-transport infrastructure.
Using published VLTI/GRAVITY performance as a benchmark~\cite{Lacour2019}, our sensitivity analysis indicates that, for the same integration time and detection threshold, implementing the proposed detection protocol and visibility estimator could improve the limiting magnitude by approximately three magnitudes. These results establish quantum-enhanced optical interferometry as a promising observational platform connecting fundamental physics, precision cosmology, and high-angular-resolution astronomy.

% body of paper here - Use proper section commands
% References should be done using the \cite, \ref, and \label commands
%\section{}
% Put \label in argument of \section for cross-referencing
%\section{\label{}}
%\subsection{}
%\subsubsection{}

%\begin{acknowledgments}
% put your acknowledgments here.
%\end{acknowledgments}

% Create the reference section using BibTeX:
\bibliography{arxiv.bib}

\end{document}